\documentclass[journal]{IEEEtran}

\usepackage{graphicx}
\usepackage{cite}
\usepackage{url}
\usepackage{xcolor}
\usepackage{tikz}
\usepackage{array} %
\definecolor{aofblue}{HTML}{2A78D6} %

\newif\iffinal
\finaltrue
\iffinal
  \newcommand{\todo}[1]{}
\else
  \newcommand{\todo}[1]{{\color{red}\textsf{[TODO: #1]}}}
\fi

\newif\ifarxiv
\arxivtrue
\ifarxiv
  \newcommand{\affilnote}{\thanks{B.~Han and H.~D.~Schotten are with RPTU University
    Kaiserslautern-Landau, Germany (e-mail: bin.han@rptu.de). Y.~Zhu is with Wuhan University,
    China. Y.~Zhao and Y.~L.~Guan are with Nanyang Technological University, Singapore.
    R.~F.~Schaefer is with Technische Universit\"at Dresden, Germany.}}
\else
  \newcommand{\affilnote}{}
\fi

\ifdefined\pdfminorversion \pdfminorversion=7 \fi

\begin{document}

\title{All or a Fake: A Case for Deceptive Security}

\author{Bin~Han, Yao~Zhu, Yufei~Zhao,
  Rafael~F.~Schaefer,
  Yong~Liang~Guan,
  and~Hans~D.~Schotten\affilnote}

\maketitle

\begin{abstract}
Communication security has traditionally pursued a single goal: the eavesdropper should
learn nothing. This article argues for a second goal, deception, in which the eavesdropper
obtains a plausible but wrong reading of the message. Honey encryption, honeypots,
and physical-layer deception already apply a common principle: ignorance of a short key
becomes a wrong reading of the whole message. Building on rate-distortion theory and honey
encryption, we show that deception denies an eavesdropper who knows the scheme as much as
perfect secrecy does, but with a far shorter key, which makes information-theoretic protection
affordable on links with a small secret-key rate, and that it inflicts further losses on an
eavesdropper who misjudges the scheme. We
introduce all-or-fake reception, which spreads a short key over many parts with the
all-or-nothing transform and encrypts the message so that an incomplete key yields a
plausible fake. Where the transform alone lets an eavesdropper recognize the correct
completion of a short missing part, all-or-fake reception protects the message from the first
missing bit. This property makes
the transmission structure, the timing, order, and other choices besides the payload, a
practical carrier for the key, even though an eavesdropper observes much of it. We compare
carriers, from packet timing to the spatial structure of the radiated field, and outline open
problems for five research communities.
\end{abstract}

\begin{IEEEkeywords}
Deceptive security, physical-layer security, honey encryption, all-or-nothing transform,
rate-distortion secrecy, physical-layer deception.
\end{IEEEkeywords}

\section{Introduction}
\label{sec:intro}

Security in communication networks has traditionally pursued one goal: an eavesdropper,
Eve, should learn nothing about the messages that a transmitter, Alice, sends to a legitimate
receiver, Bob. Information theory states the price of this goal precisely. Perfect secrecy
requires a key with at least as much entropy as the message~\cite{shannon1949secrecy}, or a
channel advantage of Bob over Eve that supplies secret bits at the rate of the
message~\cite{wyner1975wiretap}. Computational cryptography avoids this price by relying on
pre-shared keys and on hardness assumptions, which in turn require key management and trust
in those assumptions. On many wireless links, neither price is easy to pay: devices meet
without a shared secret, and the secret-key rate that the channel provides is a small
fraction of the link rate.

A second goal is available: a system can let Eve obtain a plausible but wrong reading of the
message. Cyber defense has used this idea for
decades in honeypots and decoys~\cite{han2018deception}, cryptography has formalized it in
honey encryption~\cite{juels2014honey}, and physical-layer deception has shown that it
protects radio links even against eavesdroppers who know the
scheme~\cite{chen2025PLDnom,han2026venena}. These lines of work share a principle that, to our
knowledge, has not yet been stated as a goal of communication security with its own metric
and key-cost analysis: ignorance of a short key can be turned into a wrong reading of an
entire message.

In this article, we argue for deceptive security as a goal of its own. We define its goal,
its metric, and the principle that cryptography, cyber defense, and wireless communications
share, and show that deception reaches the protection of secrecy with far less key. We
introduce all-or-fake reception, which adds honey encryption on top of an all-or-nothing
transform of the key and thereby protects a message from the first missing key bit, whereas
the transform alone protects it only when the missing part is too long to search. This
property makes the transmission structure, the timing, order, and other choices that Alice
makes besides the payload, a practical key carrier, although an eavesdropper observes much of
it.

The remainder of this article is organized as follows. Sec.~\ref{sec:goals} defines secrecy
and deception as security goals, and Sec.~\ref{sec:key} compares the key that each of them
needs. Sec.~\ref{sec:aof} introduces all-or-fake reception, and Sec.~\ref{sec:carriers}
compares carriers for the key. Sec.~\ref{sec:open} lists open problems for the communities
involved, and Sec.~\ref{sec:conclusion} concludes the article.
\section{Secrecy and Deception as Security Goals}
\label{sec:goals}

Secrecy-based security aims to leave Eve ignorant of the message. Shannon showed that perfect secrecy
requires a key with at least as much entropy as the message~\cite{shannon1949secrecy}, and
Wyner~\cite{wyner1975wiretap} and Csisz\'ar and K\"orner~\cite{csiszar1978broadcast} showed
that a channel advantage of Bob over Eve can replace the key at rates up to the secrecy
capacity. In all of these settings, Eve lacks information about the message and knows that
she lacks it. The corresponding metric is equivocation, the uncertainty about the message
that remains after Eve observes her channel output.

Deceptive security aims at a different outcome: Eve adopts a wrong reading of the message
and acts on it, instead of remaining uncertain. Its metric is \emph{distortion}, which we
define as the loss that Eve incurs by acting on her reading. Under a loss that only
distinguishes right from wrong readings, distortion reduces to the probability that Eve adopts
a wrong reading; normalized by the level that she reaches from the source statistics alone,
it measures how complete a fake is, equaling one for a complete fake. Deception does not require Eve
to be ignorant of the message as a whole. It requires her to be ignorant of a short
\emph{key} that decides how the public part of the transmission is read: under the correct
key, the public part decodes to the true message, and under a wrong or missing key, it
decodes to a plausible wrong one.

This principle already operates in three communities under different names. In
cryptography, honey encryption encodes messages so that decryption under a wrong key yields
a plausible plaintext, and an attacker who tries keys cannot recognize the correct
one~\cite{juels2014honey}. In cyber defense, honeypots and honeytokens present decoys that an
intruder cannot tell apart from real assets~\cite{han2018deception}.
In wireless communications, physical-layer deception sends a deceptively encrypted message
over the public channel and its key over a physical-layer secure
channel~\cite{chen2025PLDnom}. In the strong form of this scheme, a wrong key decrypts the
public message to a different but plausible message; a semantic variant superimposes a decoy
image and a weaker correction that only a receiver with a better channel can
apply~\cite{han2026venena}. In the weak form, each
public message is either true or fake; a key that recovers the true message accompanies
every fake one, and a litter sequence that resembles a key is sent otherwise, so that Eve
cannot tell whether a key exists. In each case, the secrecy of a short key becomes deception
about a larger message.

Since Bob must recover the true message, he always holds something that Eve lacks, such as
the key, a better channel, or a more complete reception. We consider a passive Eve and, as
the worst case, an \emph{informed} one, who knows the scheme and the source statistics. Since
she can always ignore what she receives, additional information never lowers her expected
payoff. Deception can therefore at best hold her at the payoff that she would reach from the
source statistics alone, the level of perfect secrecy, but it reaches this level with a far
shorter key. Knowing that her reading may be wrong, she abstains unless she cannot tell a
fake from the truth. An Eve who misjudges the source or the frequency of fakes, or who
ignores that deception is in use, acts on wrong readings and suffers losses beyond that
level.

Beyond the losses of a successful deception, its mere possibility changes Eve's behavior: in
experiments with human attackers, decoys affected attack behavior most when the attackers were
told that deception was present~\cite{fergusonwalter2021efficacy}, an effect that requires no
further resources. Since a deceptive scheme can always fall back to secrecy, the best
distortion that deception imposes with given resources is never lower than that of secrecy,
and physical-layer deception outperforms conventional physical-layer security on radio
links~\cite{chen2025PLDnom}.
\section{How Much Key Deception Needs}
\label{sec:key}

\begin{figure}[!t]
\centering
\includegraphics[width=\columnwidth]{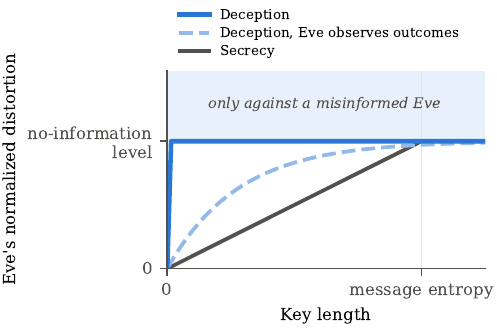}
\caption{Eve's normalized distortion versus key length (qualitative sketch).}
\label{fig:keycost}
\end{figure}

Secrecy requires a key with at least as much entropy as the message, or a channel advantage
that supplies secret bits at the rate of the message; deception requires much less, as
Fig.~\ref{fig:keycost} sketches. When every wrong key yields a reading that is
distributed like a true message, an attacker who tries keys cannot rank the candidates beyond
what the source statistics suggest, and her probability of adopting the true one is about
the larger of two to the power of minus the key entropy and the probability of the most
likely message~\cite{juels2014honey}. A 64-bit key therefore leaves an Eve who must commit
to a single reading no better off than guessing from the source statistics, whatever the
message length; no key can do more, since guessing needs none.

Information theory also measures secrecy by the eavesdropper's distortion. Schieler and Cuff
showed that, as long as Eve
observes nothing about the source beyond the transmission, any positive secret-key rate
keeps her distortion at the level she could reach from the source statistics alone, and
that observing even a few source symbols removes this guarantee~\cite{schieler2014ratedistortion}. The key must therefore grow when Eve
learns about the source outside the transmission, for instance from side information or from
the observed consequences of earlier messages, cases in which a short key fails under secrecy
as well. Otherwise, the key that deception needs is short, and its length does not grow with
the message.

The wire-tap channel~II makes the contrast concrete for an eavesdropper who sees much, but
not all, of a transmission. If Eve observes any 90\% of the transmitted symbols, chosen by
her and unknown to Alice, secrecy can protect content at no more than 10\% of the link
rate~\cite{ozarow1984wiretapII}. Applied to the bits of a single 1500-byte packet, coset
coding still extracts up to 1200 secret bits, enough for many short keys for deception.

This difference matters most on wireless links, where the secret-key rate of a channel
advantage is often far too small to protect content by secrecy, yet sufficient to renew a
short key for every critical message, without pre-shared secrets or key management. In our
view, this is the strongest argument for deceptive security: it makes information-theoretic
protection affordable where secrecy is not.
\section{All-or-Fake Reception}
\label{sec:aof}

When part of a transmission is missing, an error-correcting code yields part of the message,
which also benefits Eve, whereas Rivest's all-or-nothing transform~\cite{rivest1997aont}
yields output that is indistinguishable from noise. Deception requires a third outcome, which
we call \emph{all-or-fake} (AoF) reception: complete reception yields the true message, and
incomplete reception yields a plausible fake. AoF builds on top of the all-or-nothing
transform, much as physical-layer deception builds on a secret channel: the transform protects
a short key, and the message, encrypted under this key, reaches Eve as a plausible fake unless
she holds the whole key. We propose AoF as a basic building
block of deceptive security, in the role that the all-or-nothing transform plays for secrecy.

\begin{figure*}[!t]
\centering
\includegraphics[width=\textwidth]{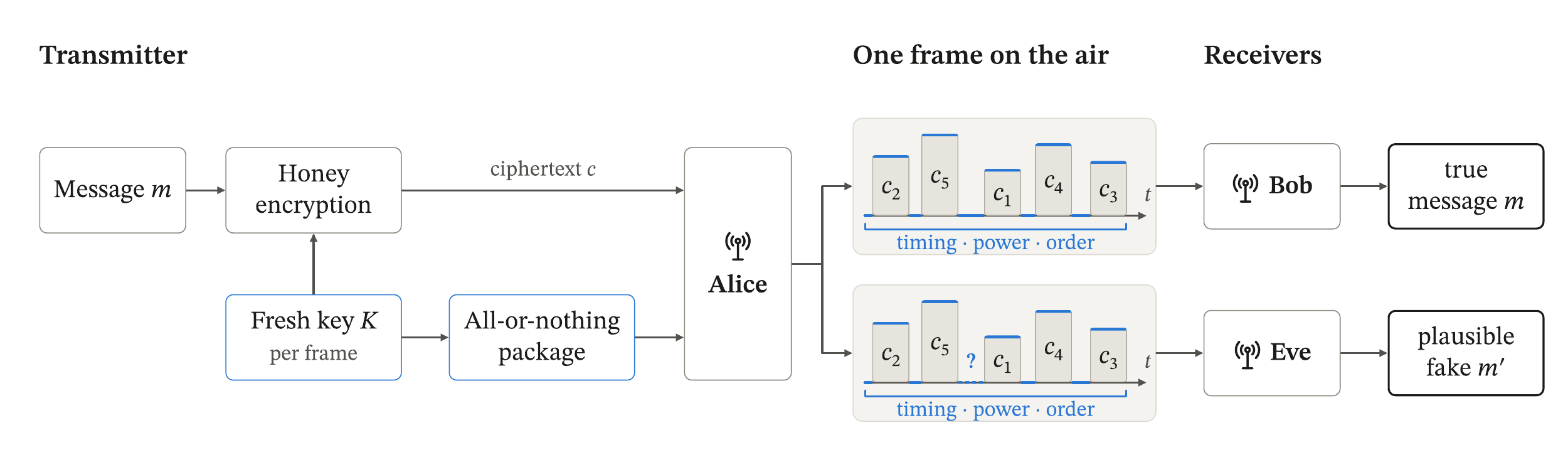}
\caption{All-or-fake construction for one frame: the ciphertext travels in the payloads and
the all-or-nothing package of the key in the transmission structure, of which Eve misses one
gap.}
\label{fig:architecture}
\end{figure*}

We consider AoF at the level of a frame, the group of $N$ packets that carries one critical
message. Alice draws a fresh short key for the frame, encrypts the message with honey
encryption, so that every key decrypts to a plausible message~\cite{juels2014honey}, and
sends the ciphertext in the payloads of the frame. She then encodes the key into an
all-or-nothing package and conveys it on a carrier that Sec.~\ref{sec:carriers} discusses,
such as the transmission structure of the frame. The package need not be split by packet:
the timing and power of each packet carry a share of their own, whereas the order of the packets spreads
bits over the whole frame. Bob, who receives the entire package, recovers the key and the true
message; Eve, who misses any part of it, holds an incomplete key, as
Fig.~\ref{fig:architecture} illustrates.

Exposing the ciphertext is a deliberate price. In the sense of secrecy, it leaks: it narrows
the message down to the candidates that the key bits Eve misses leave open. Honey encryption
makes each candidate a plausible message, so that the leak reaches Eve as a wrong reading.
As in physical-layer deception, this trade pays off where acting on a fake costs Eve more
than receiving nothing.

The honey layer also decides what Eve gains when she tries to complete what she missed. An
eavesdropper who lacks $b$ bits of the package can try all $2^b$ completions. With the
all-or-nothing transform alone, that is, with a conventional cipher, the correct completion
decrypts to a meaningful message and every other completion to noise, so the meaningful output
acts as an integrity check that singles out the truth, and the missing part protects the
message only if it is longer than Eve can search. With AoF, every completion decrypts to a
plausible message, the search yields $2^b$ equally plausible readings, and Eve adopts the true
one with probability $2^{-b}$, however much computation she spends. AoF thus protects the
message from the first missing bit onward, while the package still ensures that the bits she
observes reveal nothing about the key and hides the activation flag discussed below.
The guarantee holds while Eve must commit to one reading; if she can act on or test a list of
candidates, her distortion collapses once the list covers the $2^b$
completions~\cite{schieler2016henchman}.

\begin{figure}[!t]
\centering
\includegraphics[width=\columnwidth]{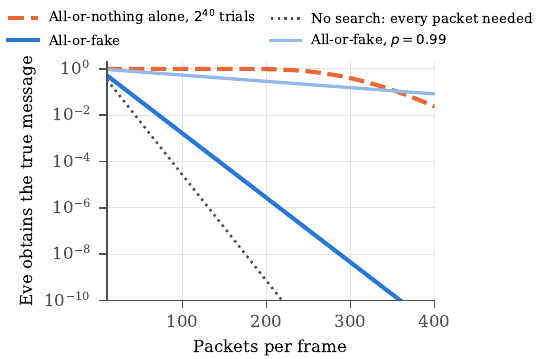}
\caption{Eve's success versus frame length, for 1.4~key bits per packet, all of which she
loses with a missed packet, and a reception probability of $p = 0.9$ unless noted. With the
all-or-nothing transform alone, she succeeds whenever her missed bits fit the search budget.}
\label{fig:recognizer}
\end{figure}

This difference decides the outcome whenever Eve misses only a few bits of the package, for
instance because she observes most of the structure and each element of it carries few bits.
Fig.~\ref{fig:recognizer} illustrates this case for a package split into one part of
1.4~bits per packet, a rate that inter-packet timing can reach, and an Eve who receives each
packet with probability 0.9. With 100 packets, she
completes the key with probability $3\times10^{-5}$, but she misses only about 14~bits on
average, and a search over the completions recovers the message almost surely with the
transform alone; even with a search budget of $2^{40}$ trials, she still succeeds
with probability 0.4 at 300 packets. Under AoF, her probability of adopting the true message
is $1.6\times10^{-3}$ at 100 packets and $2.7\times10^{-6}$ at 200 packets. If she receives
99\% of the packets, it rises to 0.54 at 100 packets: AoF protects only what Eve misses. For
timing, the erasure model even overstates her loss, since a packet missed between two
received ones hides only how a known interval divides.

\begin{figure}[!t]
\centering
\includegraphics[width=\columnwidth]{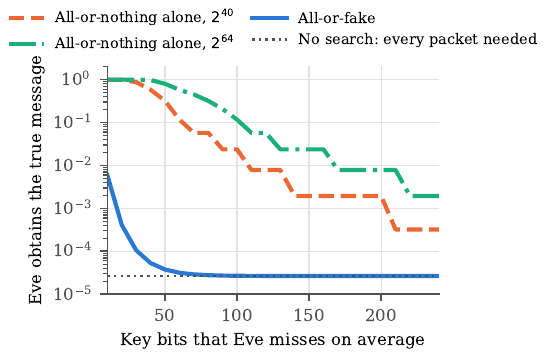}
\caption{Eve's success versus the key bits that she misses on average, varied through the key
bits per packet, for 100 packets and $p = 0.9$. The curves of the transform alone form steps because
Eve misses whole packets.}
\label{fig:boundary}
\end{figure}

The advantage has a clear boundary, which Fig.~\ref{fig:boundary} shows for a frame of 100
packets as the key bits per packet, and with them the bits that Eve misses, increase. The
transform alone denies Eve the message only once these bits exceed her search budget. With a budget of $2^{40}$ trials, she still obtains the message with probability 0.58
when she misses 40~bits on average and with probability 0.024 at 100~bits, and a budget of
$2^{64}$ trials shifts these values to 0.98 and 0.12. Even at 200 missed bits, the frames in
which she happens to miss only one or two packets leave her a success probability of
$2\times10^{-3}$. Under AoF, her success probability comes within a factor of two of the
floor of $2.7\times10^{-5}$, at which she succeeds only in the frames that she receives
completely, once she misses about 40~bits, whatever
her computing power. Beyond the search budget, the transform alone also denies Eve the
message, and the honey layer leaves her with a plausible fake.

Two requirements make such a construction work. First, the fakes must be distributed like
true messages under a model of the message source and independently of the true message, so
that a fake shares with the truth only what the source statistics already reveal and an Eve
who knows these statistics cannot rank it below the truth~\cite{juels2014honey}; side
information about the message weakens this guarantee, as discussed in Sec.~\ref{sec:key}. Second, the message must
not carry a public integrity check, because such a check would return to Eve the recognizer
that AoF removes. Bob's confidence therefore rests on his reception of the parts. In most
carriers, a receiver can tell which parts it lacks, for instance from a missing packet, so
Bob can request those parts again, although a retransmission may also complete Eve's copy.
Parts that Bob mismeasures without noticing, or that an active attacker alters, would lead
him to a fake, so his probability of reading a fake is a design metric of its own.

AoF can also adopt, per frame, the random activation of the weak form of physical-layer
deception~\cite{chen2025PLDnom}: some frames carry the true message and a litter sequence in
place of the key, others a fake and a key that recovers the truth, and a flag inside the
package tells Bob which applies. An Eve who lacks part of the package cannot tell the two
kinds apart. If acting on a true message gains her $G$ and acting on a fake costs her $L$,
acting pays off only when the fraction of true frames, which Alice sets, exceeds $L/(G+L)$.
Below this threshold, an informed Eve abstains; above it, she acts and bears the losses of the
fakes, whereas an Eve who is not fully informed loses on every fake that she meets.

\section{Transmission Structure as a Key Carrier}
\label{sec:carriers}

\begin{table*}[!t]
\centering
\caption{Carriers for the key of a deceptive transmission.}
\label{tab:carriers}
\footnotesize
\begin{tabular}{@{}>{\raggedright\arraybackslash}p{2.7cm}>{\raggedright\arraybackslash}p{3.4cm}>{\raggedright\arraybackslash}p{3.8cm}>{\raggedright\arraybackslash}p{3.2cm}>{\raggedright\arraybackslash}p{2.9cm}@{}}
\hline
Carrier & Key capacity grows with & Eve's missing part stems from & Cost of the key & Deployment \\
\hline
Physical-layer secret channel & secrecy rate and channel uses per packet & Bob's signal-to-noise advantage & about one content bit per key bit (superposition coding) & new physical-layer coding \\
In-band spreading & payload share allocated to the key & packets that Eve does not receive & payload bits & application layer \\
Transmission structure & number of exploited degrees of freedom (timing, order, length, path, MCS, power, spatial configuration) and settings per degree; bits add across independent degrees & choices that Eve cannot observe: packets that she misses, noisy timing, unseen paths, field configurations that she cannot resolve & none for equivalent settings; rate, energy, or metasurface reconfiguration otherwise & configuration of existing stacks where the sender controls timing and MCS, e.g., sidelink or IoT; metasurfaces for the spatial configuration; randomization detectable \\
\hline
\end{tabular}
\end{table*}

AoF needs a carrier that conveys the parts of the key and delivers them to Bob more reliably
than to Eve. Two quantities characterize such a carrier: its capacity for key bits, and the
number of those bits that Eve misses. The capacity determines how long a key the carrier can
deliver per packet or per frame. The missing part determines whether the all-or-nothing
transform alone would already deny Eve the message, as it does when she misses more bits than
she can search, or whether the protection rests on the honey layer of AoF. Table~\ref{tab:carriers} compares three
carriers in these terms.

A physical-layer secret channel, as used by physical-layer
deception~\cite{chen2025PLDnom}, derives Eve's ignorance from Bob's signal-to-noise advantage
and can carry a separate key in every packet, at the cost of about one content bit per key
bit within the rate region of superposition coding~\cite{csiszar1978broadcast} and of new
physical-layer coding. A key spread over the payloads needs no change below the application
layer; Eve's ignorance then stems from the packets that she misses, as in the wire-tap
channel~II~\cite{ozarow1984wiretapII}, and long parts make her missing part long enough for
the transform alone to deny her the message.

The transmission structure consists of the choices that Alice makes besides the
payload: the timing and order of packets, their length and path, the modulation and coding
scheme (MCS), the transmit power, and, at the physical layer, the spatial configuration of the
radiated field. Covert-channel research has used several of these choices to hide
data~\cite{zander2007covert}. The capacity of the structure depends on how many of these
degrees of freedom are exploited and how many admissible settings each offers: a choice among
$M$ equivalent paths carries $\log_2 M$~bits, the order of $k$ interchangeable packets up to
$\log_2 k!$~bits, of which one missed packet hides at most $\log_2 k$, and inter-packet timing
through a queue with exponential service times about 1.4~bits per packet at the packet rate
that maximizes its throughput, and more per packet at lower rates~\cite{anantharam1996bits};
over a direct link, timing resolution and jitter set the limit. Since the degrees of freedom are
largely independent, the numbers of their settings multiply, and their bits add: exploiting
several of them together yields the sum of their capacities, reduced only by the couplings
between them, such as those between transmit power and spatial focusing.

The spatial configuration shows how far this capacity reaches: Zhao et al.\ let a metasurface
steer each chip of a spreading code to one of two focal spots, so that an eavesdropper away
from the spots observes a wrong code~\cite{zhao2025wavefield}. This spends key at the chip
rate; a short key per frame, spread by AoF over a few chips, would let the metasurface switch
far less often.

The structure differs from the other carriers in how little of it Eve misses. Much of the
structure is visible to any receiver of the packets: length, MCS, and power are observed for
every packet that Eve receives, the MCS is even signaled in unencrypted headers, and path
choices can be inferred from the sequence numbers seen on a single link. Eve therefore misses
mainly the choices of the packets that she does not receive, those that she observes only with
noise, such as their timing, and the field configurations that she cannot resolve from her
position. Her missing part grows with the capacity only through the packets that she misses
and the degrees of freedom that she cannot observe; stacking degrees of freedom that she
observes in the packets she receives therefore lengthens her missing part far less than it
raises the capacity. The missing part can thus remain short even when the capacity is large, which is the regime of
Fig.~\ref{fig:recognizer}, where the transform alone fails and AoF still protects the
message; it covers, for instance, an Eve close to a focal region who searches the few
configurations that she resolved unreliably, a threat that spatial selectivity alone does not
rule out. The structure has two further properties that suit AoF. Most of its degrees of
freedom need neither payload nor new physical-layer coding: order, timing, and length are set
at the upper layers, the path through routing policy, and the MCS and power through the
link-adaptation and power-control functions of existing radios; only the spatial
configuration requires hardware such as programmable metasurfaces. Randomized structural
choices also look alike whether or not they carry a key, so the litter of frame-level random
activation adds no cost beyond that of the randomization, whereas the weak form of
physical-layer deception spends physical resources on it.

The structure also has clear costs. Randomizing structural choices departs from the
deterministic behavior of current protocol stacks, which the statistical tests of
covert-channel detection can reveal. Choices among equivalent settings, such as the order of
independent packets or one of several equal-cost paths, cost nothing, whereas an MCS or power
level below the link-adapted one costs rate or energy, and every change of the spatial
configuration costs a reconfiguration of the metasurface. In deployment, a frame of many
packets also delays the message until the frame is complete, cellular schedulers rather than
the sender set timing and MCS, and bursty losses correlate the parts that Eve misses, which
makes sidelinks, ad hoc IoT links, and devices without shared secrets the natural first
targets.

The carriers therefore differ in where Eve's missing part comes from and how long it tends to
be. The unit over which the key is spread follows from
the capacity per unit: a unit that holds a key of sufficient length supports deception per
unit, as the physical-layer secret channel does per packet, whereas smaller units must be
aggregated into frames. The all-or-nothing transform alone denies Eve the message only when
her missing part exceeds her search budget; the honey layer of AoF removes this condition,
which matters most for carriers of which Eve observes the larger part, as she does for the
transmission structure.
\section{Open Problems}
\label{sec:open}

Table~\ref{tab:open} lists five problems that the argument leaves open, each in the expertise
of a different community. Their asymptotic counterparts are partly understood: rate-distortion
theory characterizes how the disclosure of outcomes erodes deception over long
sequences~\cite{schieler2014ratedistortion}, and the guarantee of honey encryption is known to
weaken under side information~\cite{juels2014honey}. Beyond these problems, radiated fakes also
reach third parties, such as other receivers and safety monitors, which favors closed
settings, such as industrial or tactical networks, over public services.

\begin{table*}[!t]
\centering
\caption{Open problems of deceptive security.}
\label{tab:open}
\footnotesize
\begin{tabular}{@{}>{\raggedright\arraybackslash}p{2.4cm}>{\raggedright\arraybackslash}p{11.6cm}>{\raggedright\arraybackslash}p{2.0cm}@{}}
\hline
Problem & Open question & Community \\
\hline
Informed adversary & How fast does Eve's observation of outcomes, such as the route of a vehicle after a command, erode deception in finite frames, and how much fresh key or which activation probability restores it? & decision theory \\
Bob's reliability & Without a public integrity check, structural parts that Bob mismeasures or an attacker shifts mislead him; which codes and feedback raise his probability of completing a frame without raising Eve's? & coding \\
Plausible fakes & Which encoders keep fakes plausible for structured, context-dependent traffic such as commands and coordinates, and how can their normalized distortion be estimated? & cryptography \\
Carriers & What does an eavesdropper at each layer observe of each carrier, how can randomized structure escape detection~\cite{zander2007covert}, and which coalitions of legitimate receivers, such as the weaker users of non-orthogonal multiple access, must not complete the key? & networking \\
Key supply & How can wire-tap coding, packet erasures, and channel-based key generation be combined into a steady supply of short keys at the rate of critical messages? & physical-layer security \\
\hline
\end{tabular}
\end{table*}
\section{Conclusion}
\label{sec:conclusion}

This article has argued that deception deserves a place beside secrecy as a goal of
communication security. Deception measures success by the loss that Eve incurs when she
acts on a wrong reading, and it converts Eve's ignorance of a short key into such a wrong
reading. Honey encryption, honeypots, and physical-layer deception already apply this
principle in cryptography, cyber defense, and wireless communications.

Two technical observations support this position. First, deception denies an informed Eve as much as
secrecy does with far less key: a key that Eve cannot guess suffices, as long as the fakes are
plausible and Eve holds no side information about the message, and an Eve who misjudges the
scheme suffers further losses. Second, all-or-fake reception protects a
message from the first bit of the key that Eve misses, whereas the all-or-nothing transform
on which it builds protects it on its own only when the missing part is too long to search. The second observation turns
the structure of a transmission, much of which an eavesdropper can observe, into a practical
carrier for the key, whereas deception per packet requires a carrier that holds a full key in
every packet, such as the physical-layer secret channel.

The open problems span decision theory, coding, cryptography, networking, and physical-layer
security. We hope that each of these communities finds in deceptive security a problem worth
taking up.

\bibliographystyle{IEEEtran}
\bibliography{references}

\end{document}